\pdfoutput=1
\documentclass[journal,twoside,web]{ieeecolor}
\usepackage{generic}
\usepackage{cite}
\usepackage{amsmath,amssymb,amsfonts}
\usepackage{graphicx}
\usepackage{algorithm,algorithmic}
\usepackage{hyperref}
\usepackage{booktabs}
\usepackage{multirow}
\usepackage{makecell}
\usepackage[table]{xcolor}
\usepackage[T1]{fontenc}
\usepackage{needspace}

\hypersetup{hidelinks=true}
\usepackage{eso-pic}
\AddToShipoutPictureFG*{\AtPageUpperLeft{\put(\LenToUnit{0.62in},\LenToUnit{-0.14in}){\parbox[t]{\dimexpr\paperwidth-1.24in\relax}{\centering\fontsize{6.3}{7.3}\selectfont
Author's accepted manuscript. Accepted for publication in IEEE Journal of Biomedical and Health Informatics, DOI: \href{https://doi.org/10.1109/JBHI.2026.3718492}{10.1109/JBHI.2026.3718492}.
\copyright~2026 IEEE. Personal use of this material is permitted. Permission from IEEE must be obtained for all other uses, in any current or future media, including reprinting/republishing this material for advertising or promotional purposes, creating new collective works, for resale or redistribution to servers or lists, or reuse of any copyrighted component of this work in other works.}}}}
\usepackage{textcomp}
\def\BibTeX{{\rm B\kern-.05em{\sc i\kern-.025em b}\kern-.08em
    T\kern-.1667em\lower.7ex\hbox{E}\kern-.125emX}}
\begin{document}

\title{Smartphone-Based Detection of Abnormal Lung Sounds Using Domain-Adaptive Deep Learning}

\author{Seunggyu Jeong,
        Sungwoo Nam,
        Seongkwan Jung,
        and Seong-Eun Kim,~\IEEEmembership{Senior Member,~IEEE}
\thanks{Manuscript received August 31, 2025. This work was supported by the National Research Foundation of Korea (NRF) funded by Korean Government under Grants RS-2026-25492338 and RS-2025-23963845, and by the AI Seoul Tech Research Support Program of the Seoul Future Foundation. \em(corresponding author: Seong-Eun Kim)}%
\thanks{S. Jeong and S.-E. Kim are with the Department of Applied Artificial Intelligence, Seoul National University of Science and Technology, Seoul 01811, Republic of Korea (e-mail: \mbox{sekim@seoultech.ac.kr}).}%
\thanks{S. Nam and S. Jung are with the Department of Pediatrics, Woori Children’s Hospital, Guro-gu, Seoul 08291, Republic of Korea.}
}

\maketitle

\begin{abstract}

Auscultation is a fundamental clinical practice for detecting respiratory abnormalities, but accurate interpretation requires specialized medical expertise. With the increasing adoption of electronic stethoscopes, large-scale datasets have enabled active research on deep learning for the detection of abnormal lung sounds. However, electronic stethoscopes remain costly and impractical for widespread use in everyday care. Smartphones, by contrast, are ubiquitous and equipped with sensitive microphones, offering a promising alternative for accessible auscultation and remote patient monitoring (RPM). Nevertheless, the scarcity of labeled smartphone recordings and acoustic disparities between consumer-grade microphones and medical-grade stethoscopes pose significant challenges for developing robust deep learning models. To address this gap, we recruited 611 pediatric patients, of whom 147 provided immediate-sequence paired recordings using both an electronic stethoscope and a smartphone, enabling direct analysis of device-specific spectral shifts. An additional external cohort of 48 patients was recorded exclusively with smartphones at a separate site to support independent validation. Using these datasets, we developed a domain-adaptive deep learning framework that integrates a smartphone-specific preprocessing pipeline to mitigate acoustic mismatch with a directional MixStyle module embedded in an audio spectrogram transformer, thereby adapting stethoscope features toward the smartphone domain. The framework was rigorously evaluated, achieving AUROCs of 0.911 on the primary dataset and 0.862 on the external smartphone-only cohort, consistently outperforming models trained solely on smartphone recordings. These findings demonstrate that combining stethoscope and smartphone data through domain adaptation enables accurate smartphone-based detection of abnormal lung sounds, establishing a validated pathway for scalable and cost-effective in-home respiratory RPM.

\end{abstract}


\section{Introduction}
\label{sec:introduction}

\IEEEPARstart{T}{he} healthcare paradigm is shifting from hospital-centric treatment to personalized, preventive care and remote patient monitoring (RPM), driven by advances in Artificial Intelligence (AI) and the Internet of Medical Things (IoMT) \cite{ref13,ref25,ref29}. This transition enables continuous status tracking, earlier intervention, and data-driven decision support \cite{ref27,ref28,ref66}. The COVID-19 pandemic further accelerated remote care and, together with population aging, underscored the need for AI-driven RPM systems that support longitudinal management at home \cite{ref15,ref16,ref26,ref63,ref64}.

Respiratory disease in children remains a major global health concern, drawing sustained attention from the World Health Organization (WHO) \cite{ref1,ref2,ref3,ref6,ref39}. Asthma, bronchiolitis, and pneumonia are consistently identified as leading causes of morbidity. Infants and young children are particularly vulnerable due to their narrower airways and immature immune systems, which can lead to rapid deterioration; therefore, early detection is crucial \cite{ref12}. Clinicians traditionally rely on auscultation to identify early signs, such as crackles and wheezes; however, access is constrained by the need for in-person encounters, clinic schedules, and geographic barriers \cite{ref8,ref9,ref17}. Families often struggle to judge when medical care is necessary, and missed opportunities for timely therapy can escalate to emergency visits \cite{ref27,ref29}. These challenges underscore the need for reliable, home-based screening tools that can facilitate early detection and prompt caregivers to seek medical attention when necessary \cite{ref19}.

Smartphones, with their built-in microphones, on-device computation, and broad accessibility, provide a practical platform for home-based respiratory screening \cite{ref30,ref32,ref34}. Recent studies have demonstrated the feasibility of smartphone-based auscultation, showing that lung sounds recorded at the chest and back can be reliably perceived by clinicians to identify abnormalities \cite{ref32,ref33,ref34,ref31}. Building on this feasibility, smartphones can be integrated into RPM workflows, where caregivers capture short breathing segments at prescribed sites and AI models screen for abnormalities, forwarding alerts or summaries to clinicians. This approach offers earlier detection, reduced travel burden, and more equitable access in underserved regions \cite{ref14,ref37}.

Despite the rapid progress of deep learning methods for detecting abnormal lung sounds using electronic stethoscope data \cite{ref56, ref57, ref46, ref47, ref65, ref62}, extending these approaches to smartphones remains a significant challenge. Electronic stethoscopes emphasize clinically relevant frequency bands and suppress ambient noise, and their widespread adoption has enabled the creation of large, labeled datasets that support robust model development. In contrast, smartphone recordings are scarce, less standardized, and inherently noisier, making it difficult to train reliable deep learning models directly on such data. More critically, a substantial domain shift exists between stethoscope and smartphone recordings, as the two devices capture different spectral characteristics and waveform patterns due to their hardware design and handling artifacts \cite{ref20,ref35}. Models trained on high-quality stethoscope data therefore degrade markedly when applied to smartphone recordings, while combining the two datasets naively is ineffective because of their acoustic mismatch. Furthermore, home acquisition introduces additional variability (e.g., placement, clothing rub, room noise) that exacerbates this gap \cite{ref41}. These challenges underscore the need for new domain adaptation techniques that can bridge the acoustic differences between stethoscope and smartphone signals, enabling integrated training and deployment of deep learning models on widely available smartphones.

To address these challenges, we propose a deep learning framework specifically designed for smartphone deployment, which leverages the abundance and high-quality labels of stethoscope data. To mitigate the scarcity of smartphone recordings, we curated a paired stethoscope–smartphone dataset, in which recordings were acquired from the same child and the same auscultation site in immediate succession, enabling direct acoustic comparisons with minimal physiological drift. Building on this dataset, we performed quantitative analyses and introduced a smartphone-specific preprocessing pipeline that aligns the spectral characteristics of smartphone recordings with those of stethoscopes, thereby reducing device-induced mismatch at the signal level.

To further address residual domain shift during training, we developed a directional MixStyle domain adaptation technique and incorporated it into an Audio Spectrogram Transformer (AST) \cite{ref51,ref52,ref53}. Here, stethoscope recordings are treated as the source domain, and smartphone recordings are treated as the target domain, reflecting the intended deployment environment. By blending feature statistics from the target domain into source representations during training, this approach makes stethoscope data appear ``smartphone-like'' while preserving its label quality and volume. We evaluated our framework not only through patient-level cross-validation on the primary cohort but also on an independent smartphone-only cohort from a different clinical site, directly testing its robustness to site, population, and workflow variability. This is an essential step for translational readiness.  In addition, we conducted deployment-oriented analyses, including robustness to realistic background noise, comparison with capacity-controlled CNN and alternative domain-adaptation baselines, and probability calibration to support human-in-the-loop use.

Our framework is formulated as a binary classification task, distinguishing abnormal from normal lung sounds, where abnormal refers to the presence of crackles or wheezes. This design reflects clinical screening practice, where the critical question is whether abnormal respiratory sounds are present, since their detection is sufficient to warrant further medical evaluation. Although our analyses were conducted using data collected in controlled clinical settings, the methodological choices, smartphone-specific preprocessing and MixStyle-based domain adaptation, were explicitly designed to be robust to variation encountered in routine outpatient and home environments. Therefore, our framework provides a clinically meaningful and practical screening strategy for smartphone-based RPM. In this initial study, all smartphone recordings were acquired using a single device model (iPhone~13) in order to eliminate device-induced variability and thereby isolate site- and population-related sources of variation.

We summarize our main contributions as follows:
\begin{itemize}
    \item \textbf{Paired pediatric dataset:} an immediate-sequence, paired stethoscope–smartphone dataset enabling precise quantification of device-induced spectral shifts and addresses the scarcity of smartphone data.
    \item \textbf{Smartphone-specific preprocessing:} a signal-level pipeline of filtering and downsampling to harmonize smartphone bandwidth with stethoscope signals.
    \item \textbf{Directional MixStyle:} a target-guided feature adaptation strategy that injects smartphone style statistics into stethoscope features, improving robustness under domain shift.
    \item \textbf{Deployment-relevant validation:} external testing on an independent, smartphone-only cohort, demonstrating robustness across sites and population shifts.
\end{itemize}

The remainder of this paper is organized as follows: Section~\ref{sec:related_work} reviews related literature on respiratory sound analysis, domain-shift mitigation for biomedical audio, and smartphone-based mHealth. Section~\ref{sec:methods} presents the datasets, acquisition protocols, acoustic analyses, and the proposed model. Section~\ref{sec:results} reports internal and external validation with ablation studies. Finally, Section~\ref{sec:discussion} discusses clinical implications, limitations, and future work.

\section{Related Work}
\label{sec:related_work}

This study brings together automated respiratory sound analysis, methods for mitigating domain shift in biomedical audio, and deployment-oriented mHealth applications. In this section, we review related work spanning these areas.

Most prior studies for respiratory sound classification have relied on recordings from electronic stethoscopes or public datasets, reporting strong in-domain performance using convolutional neural networks (CNNs) and transformers applied to time–frequency representations \cite{ref56,ref57,ref46,ref47,ref65,ref62}. While such datasets provide favorable signal-to-noise ratios and standardized acquisition protocols, reported performance can be overly optimistic in the absence of patient-level splits, and reliance on specialized hardware limits scalability to home settings \cite{ref12,ref19}. In contrast, smartphone auscultation studies have been largely feasibility-oriented, showing that recordings are interpretable by clinicians and acceptable to caregivers, rather than focusing on training and validating end-to-end classifiers directly on smartphone audio \cite{ref32,ref33,ref34}. To date, studies that train deep learning models on smartphone-acquired pediatric lung sounds and include independent external validation remain scarce.

Recent review articles on acoustic-based deep learning for lung disease diagnosis summarize existing architectures, datasets, and open challenges \cite{refRev1,refRev2,refRev3}, highlighting persistent issues related to sensor variability and domain shift beyond controlled stethoscope-based recordings. Our work addresses this gap by focusing on stethoscope-to-smartphone adaptation and external validation in the smartphone domain.

 Our framework (i) quantifies the gap between stethoscope and smartphone recordings using immediate-sequence paired data and introduces a smartphone-specific signal alignment preprocessing pipeline; (ii) incorporates a directional MixStyle module that injects smartphone statistics along the frequency axis during training; and (iii) is validated through both patient-level cross-validation and independent smartphone-only external testing. To our knowledge, this is among the first smartphone-focused studies to move beyond feasibility demonstrations and to report externally validated classifier performance for pediatric lung sound screening.

To address sensor and site heterogeneity, prior work has matched distributions using statistical alignment methods such as Correlation Alignment (CORAL) and Maximum Mean Discrepancy (MMD), or learned device-invariant representations adversarially through methods such as the Domain-Adversarial Neural Network (DANN) \cite{ref58,ref59,ref60}. Within the family of style-statistics approaches, Adaptive Instance Normalization (AdaIN) and MixStyle perturb per-channel means and standard deviations to improve out-of-domain robustness in both vision and audio tasks \cite{ref51,ref52,ref53,ref61}. We adopt MixStyle in this work for three data-driven reasons.

Our analysis of paired recordings suggests that the device gap primarily manifests along the frequency axis. MixStyle operates on simple frequency-level statistics, enabling the injection of smartphone style into stethoscope features without requiring adversarial training or an explicit device response model. We further adapt MixStyle into a directional variant aligned with our deployment goal: stethoscope data, which are abundant and label-rich, are mixed toward the smartphone style expected at test time, thereby retaining their label quality while reducing domain mismatch. The method is lightweight and stable even for a relatively small pediatric cohort, requiring no auxiliary networks, only a few hyperparameters, and integrating seamlessly into the AST architecture prior to patch embedding, as confirmed by ablation studies on placement and strength.

\begin{figure}[!t]
    \centering
    \includegraphics[width=\columnwidth]{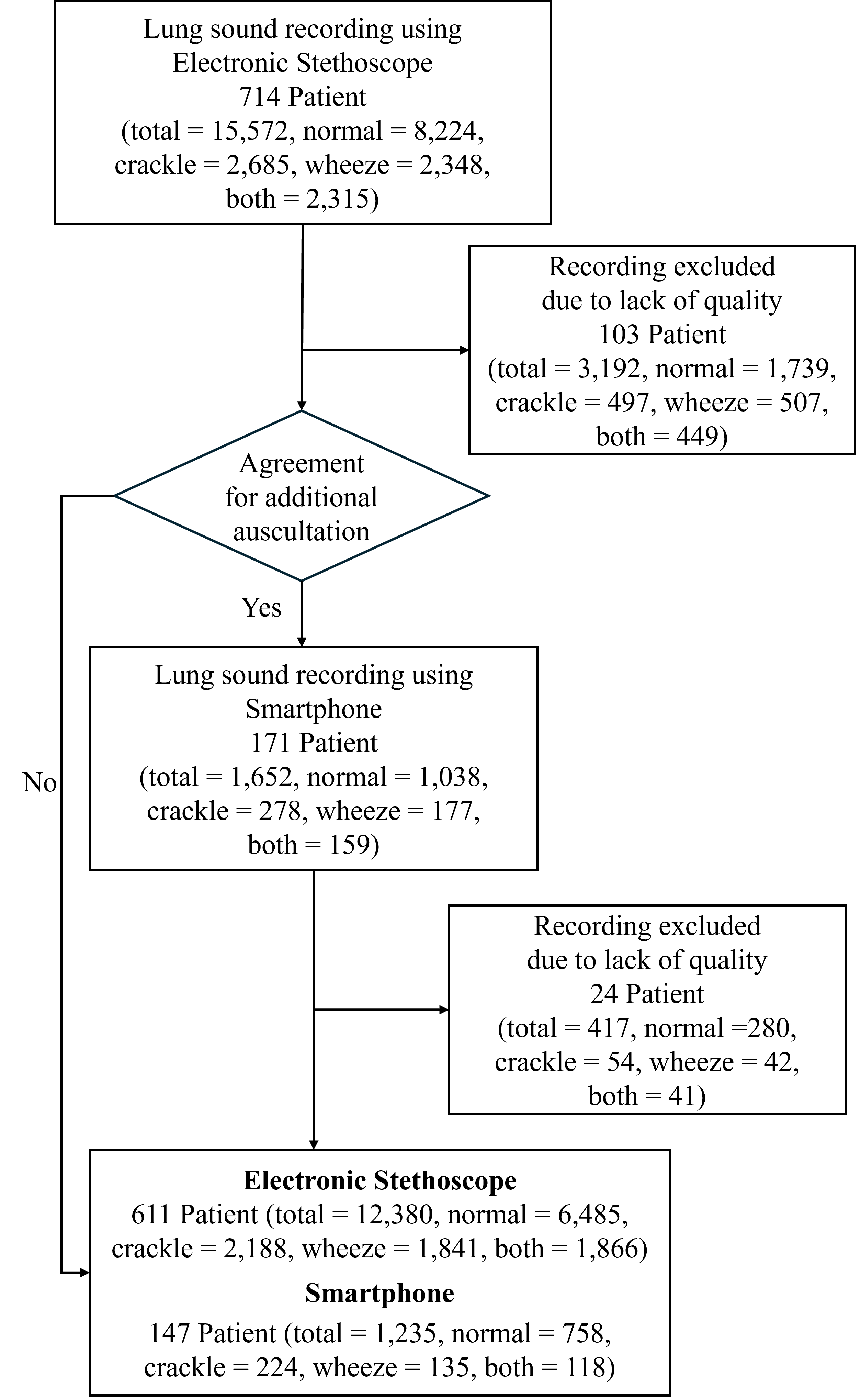}
    \caption{Study flow with enrollment, exclusions, and final sample sizes for the primary dataset.}
    \label{fig:fig1}
\end{figure}

Originally, MixStyle was introduced for domain generalization, a setting that does not assume access to target data during training. In contrast, our work reformulates it as a directional variant tailored for domain adaptation. Specifically, we leverage feature statistics from the target (smartphone) domain during training and mix them into source (stethoscope) features. This explicit adaptation encourages the model to learn representations that are robust to the stylistic characteristics of smartphone recordings. Beyond improving performance on the intended target domain, this strategy enhances resilience to broader stylistic variability, supporting generalization to novel clinical sites and populations.

\begin{table*}[!ht]
\centering
\caption{Comparison of patient demographics. The primary dataset includes both stethoscope and paired smartphone recordings. The external validation dataset consists exclusively of smartphone recordings from an independent hospital.}
\label{tab:demographics}
\resizebox{\textwidth}{!}{%
\begin{tabular}{@{}lccccccccc@{}}
\toprule
 & \multicolumn{6}{c}{Primary dataset} & \multicolumn{3}{c}{External validation dataset} \\
 \cmidrule(lr){2-7} \cmidrule(lr){8-10}
 & \multicolumn{3}{c}{Stethoscope (n=611)} & \multicolumn{3}{c}{Paired smartphone (n=147)} & \multicolumn{3}{c}{Smartphone only (n=48)} \\
 \cmidrule(lr){2-4} \cmidrule(lr){5-7} \cmidrule(lr){8-10}
 & Normal & Abnormal & \textit{P}-value & Normal & Abnormal & \textit{P}-value & Normal & Abnormal & \textit{P}-value \\
 & (n=386) & (n=225) & & (n=110) & (n=37) & & (n=35) & (n=13) & \\
\midrule
Sex (male): n (\%) & 202 (52.3) & 141 (62.7) & .04 & 46 (41.8) & 19 (59.5) & .09 & 17 (48.6) & 9 (69.2) & .34 \\
Age (months): Median (IQR) & 30 [21 to 45] & 24 [14 to 33] & <.001 & 41 [25 to 50] & 25 [16 to 36] & <.001 & 25 [15 to 47] & 17 [10 to 34] & .36 \\
\bottomrule
\end{tabular}%
}
\end{table*}

\begin{table*}[!ht]
\centering
\caption{Characteristics of lung sound samples collected for the primary and external validation datasets.}
\label{tab:samples}
\begin{tabular}{@{}lccc@{}}
\toprule
 & \multicolumn{2}{c}{Primary dataset} & External validation dataset \\
\cmidrule(lr){2-3} \cmidrule(lr){4-4}
 & Stethoscope & Paired smartphone & Smartphone only \\
 & (n=611 patients) & (n=147 patients) & (n=48 patients) \\
\midrule
Number of samples per patient, mean (SD) & 20.26 (5.4) & 8.40 (3.9) & 9.04 (4.2) \\
Total samples, n & 12,380 & 1,235 & 434 \\
\quad Normal, n (\%) & 6,485 (52.4) & 758 (61.4) & 251 (57.8) \\
\quad Crackle, n (\%) & 2,188 (17.7) & 224 (18.1) & 109 (25.1) \\
\quad Wheeze, n (\%) & 1,841 (14.9) & 135 (10.9) & 40 (9.2) \\
\quad Both, n (\%) & 1,866 (15.1) & 118 (9.6) & 34 (7.8) \\
Audio sample length (sec), mean (SD) & 3.06 (0.03) & 3.07 (0.03) & 3.09 (0.06) \\
Sampling rate (Hz) & 4,000 & 48,000 & 48,000 \\
\bottomrule
\end{tabular}
\end{table*}

Furthermore, paired datasets that capture stethoscope and smartphone recordings in immediate sequence at identical anatomical sites are extremely rare. Similarly, deployment-oriented evaluations that combine rigorous patient-level splits with an independent, smartphone-only external cohort from a different clinical site remain uncommon. By establishing both, our study provides a distinctive design that addresses two major gaps in the literature—enabling precise quantification of device-induced spectral shifts and providing externally validated demonstrations of smartphone-based lung sound screening.

\section{Methods}
\label{sec:methods}

\subsection{Ethical Consideration}

This multi-site study, conducted at Woori Children's Hospital (Seoul, Republic of Korea), was approved by the IRB of Seoul National University of Science and Technology (No.~2021-0017-02) in accordance with the Declaration of Helsinki. Written informed consent for participation and anonymized research use was obtained from the parents or legal guardians of all child participants.

\subsection{Study Population and Datasets}
This study comprises two datasets: a primary dataset used for model development and internal validation, and an external validation dataset collected exclusively with smartphones to emulate a stethoscope-free deployment scenario.

\subsubsection{Primary Dataset}
A total of 611 children (aged 0–6 years) were prospectively enrolled at Woori Children’s Hospital between October 27, 2021, and December 31, 2023. Fig.~\ref{fig:fig1} summarizes the enrollment flow, inclusion and exclusion criteria, and final sample counts for the primary cohort. Because recordings were acquired in outpatient clinics rather than emergency settings, the proportion of normal cases was higher than that of abnormal cases. All enrolled participants underwent lung sound recording with an electronic stethoscope (3M Littmann CORE). Within this cohort, 147 patients also provided paired smartphone recordings (iPhone 13), yielding a subset with immediate-sequence stethoscope–smartphone pairs. Demographic characteristics of the study population are presented in Table~\ref{tab:demographics}.

\begin{figure}[!t]
    \centering
    \includegraphics[width=\columnwidth]{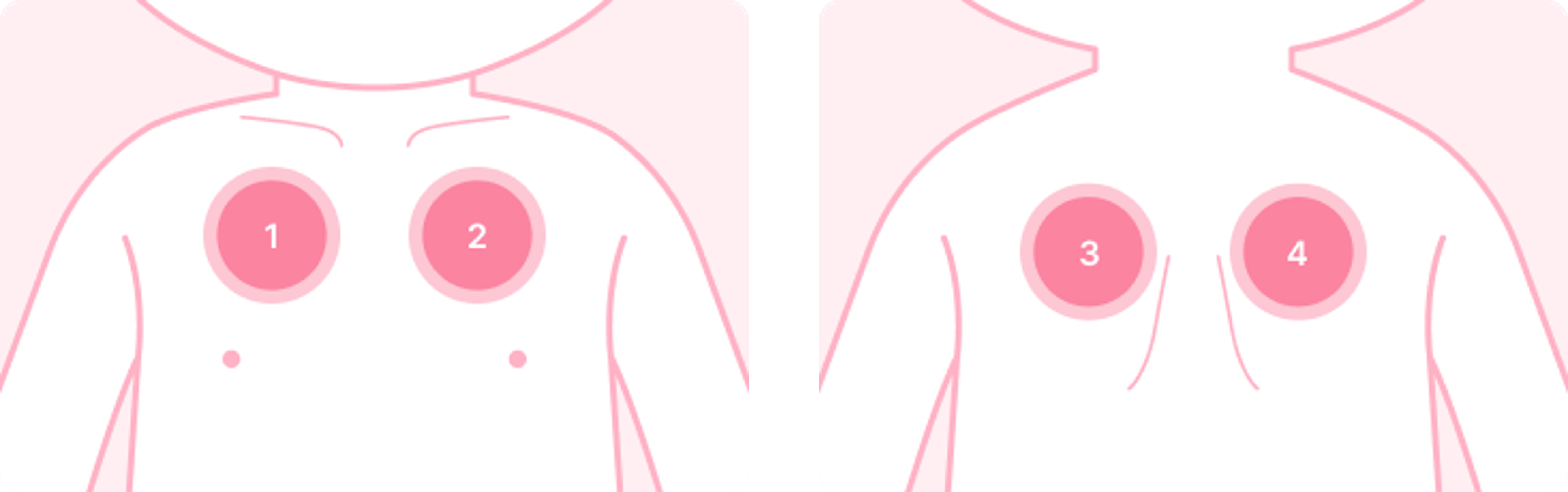}
    \caption{Four auscultation sites used for acquisition.}
    \label{fig:fig2}
\end{figure}

To standardize acquisition, lung sounds were recorded from four anatomical sites in the order of right upper lobe (RUL), left upper lobe (LUL), left lower lobe (LLL), and right lower lobe (RLL) as shown in Fig.~\ref{fig:fig2}~\cite{ref40,ref41}. At each site, recordings were obtained in immediate sequence, with the stethoscope recording followed directly by the smartphone recording at the same location, thereby minimizing temporal variation in respiratory state between modalities. All recordings were acquired during quiet tidal breathing with the child seated. The smartphone microphone was placed directly on the chest wall without a protective case, using gentle contact pressure and minimizing clothing interference. Sessions were paused if crying or coughing occurred, and such segments were excluded according to a predefined noise policy. Stethoscope signals were sampled at 4,000 Hz, and smartphone signals were sampled at 48,000 Hz. All waveforms were subsequently segmented into non-overlapping clips of approximately 3 s (stethoscope: $3.06 \pm 0.03$ s; smartphone: $3.07 \pm 0.03$ s).

Each clip was independently reviewed by two board-certified pediatricians and assigned one of four labels (normal, crackle, wheeze, or both) based on predefined acoustic criteria.  Inter-rater agreement between the two pediatricians was substantial (Cohen's $\kappa = 0.82$). For clips with initial disagreement, the two raters jointly re-reviewed the recording and assigned a consensus label. After exclusion of noisy clips, the final primary dataset comprised 12,380 stethoscope clips and 1,235 paired smartphone clips (Table~\ref{tab:samples}).

\subsubsection{External Validation Dataset}

To evaluate real-world generalizability, we prospectively collected an independent smartphone-only cohort at Woori Children’s Hospital (Seongbuk) between January and December 2023. A total of 48 children (aged 0–6 years) meeting the same inclusion criteria as the primary cohort were recorded at the same four auscultation sites (Fig.~\ref{fig:fig2}). Recordings were acquired in outpatient clinics using the same smartphone model (iPhone 13) to control for device variability and isolate site- and population-level effects. As in the primary cohort, the outpatient setting yielded a higher prevalence of normal cases. All signals were sampled at 48,000 Hz and segmented into clips of approximately 3 s ($3.09 \pm 0.06$ s). After quality control, the external dataset comprised 434 smartphone clips (Table~\ref{tab:samples}).

\subsection{Lung Sound Analysis}
The primary objective of this analysis was to quantitatively compare lung sound recordings acquired with an electronic stethoscope and a smartphone, and to characterize their similarities and differences. This comparison informed the design of preprocessing and domain adaptation steps aimed at improving diagnostic performance. If smartphone signals can approximate stethoscope recordings in terms of overall quality and key acoustic features, smartphones represent a practical and accessible option for remote respiratory assessment.

\subsubsection{Spectrogram Visualization}
For qualitative visualization, we selected matched wheeze recordings from the stethoscope and the smartphone for the same patient at the same auscultation site, with one clip per device in each matched case. Raw waveforms were resampled to 22,050 Hz for visualization purposes. This rate, commonly used in audio processing libraries such as Librosa, provides a Nyquist frequency of 11,025 Hz, which is sufficient to capture the full range of clinically relevant lung sounds, typically concentrated below 2,000 Hz \cite{ref40,ref42}. Each resampled waveform was then transformed using the short-time Fourier transform (Hann window of 2,048 samples with 75\% overlap). The resulting magnitude spectra were mapped to 128 Mel bands and log-compressed to generate log-Mel spectrograms. This visualization pipeline was used exclusively for device-level comparison and was not employed during model training. For consistency, the dynamic range and color scaling were kept identical across device plots.

\begin{figure*}[!ht]
    \centering
    \includegraphics[width=\textwidth]{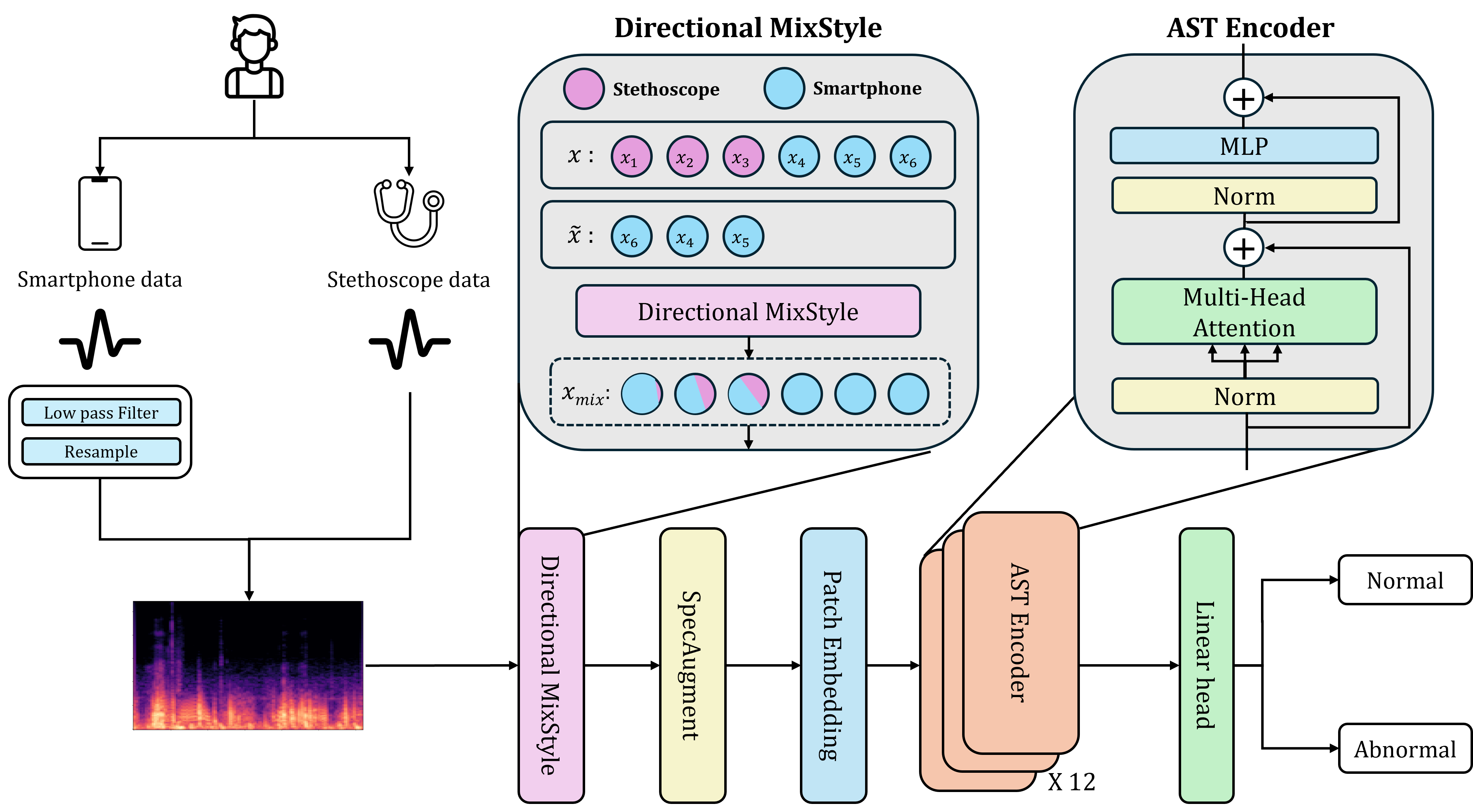}
    \caption{Proposed training pipeline for smartphone-deployed lung sound screening. Smartphone audio is low-pass filtered at 1 kHz and downsampled to 4 kHz, then all audio is converted to 128-bin log-Mel features at 16 kHz with SpecAugment. A directional MixStyle is applied once before patch embedding, from stethoscope to smartphone, followed by an AST (Patch16) encoder and a linear head for normal or abnormal classification.}
    \label{fig:pipeline}
\end{figure*}

\subsubsection{Audio Feature Extraction and Comparison}
To quantify device-related discrepancies, we analyzed 110 paired normal recordings, selecting one clip per patient from the paired subset to avoid over-representation. Three standard acoustic features were extracted: spectral centroid, spectral bandwidth, and spectral roll-off. These were computed frame-wise on magnitude spectra and summarized at the clip level by the median across frames \cite{ref43,ref44}. Results are reported for two smartphone conditions: the original signals at 48,000 Hz and the smartphone-specific preprocessed version. Guided by our device characterization, smartphone recordings were processed with an eighth-order Butterworth low-pass filter, followed by downsampling from 48,000 Hz to 4,000 Hz to match the stethoscope bandwidth and sampling rate. This alignment step reduces high-frequency content and mitigates device mismatch prior to model training.

\textbf{Spectral Centroid}:
 The spectral centroid measures the “center of mass” of the frequency spectrum, indicating where the majority of the signal’s energy is concentrated. A higher spectral centroid implies that a recording contains more high-frequency content. In the context of our study, this feature highlights the difference between devices: the stethoscope, which emphasizes low-frequency components clinically relevant for auscultation, versus the smartphone, which captures a wider frequency range including higher-frequency content and potential ambient noise. For a signal's frequency representation $X[k]$, the centroid $f_c$ is defined as:
\begin{equation}
    f_c = \frac{\sum_{k} f_k\,|X[k]|^2}{\sum_{k} |X[k]|^2}
\end{equation}
where $f_k$ is the frequency bin corresponding to $k$. Larger $f_c$ values indicate relatively greater energy in higher-frequency regions.

\textbf{Spectral Bandwidth}:
Spectral bandwidth (BW) quantifies how widely dispersed the signal’s energy is around its center frequency, thereby reflecting the effective frequency range captured by the recording device. Based on the frequency-domain representation $X[k]$ and the previously defined spectral centroid $f_c$, BW is calculated as:
\begin{equation}
    \mathrm{BW} = \sqrt{\frac{\sum_{k} (f_k - f_c)^2\,|X[k]|^2}{\sum_{k} |X[k]|^2}}
\end{equation}
where $|X[k]|^2$ represents the power at that frequency bin. A larger $\mathrm{BW}$ indicates that energy is more widely dispersed across frequencies, whereas a smaller $\mathrm{BW}$ suggests energy concentrated near $f_c$ (i.e., a narrower effective passband).

\textbf{Spectral Roll-off}:
Spectral roll-off represents the frequency below which a specified percentage (commonly 85\% or 90\%) of the total spectral energy is contained. It provides a quantitative indicator of how much high-frequency content is present in the signal. Given a proportion $q$ (we use $q{=}0.85$), the roll-off frequency $f_{\mathrm{roll}}$ is defined as the bin-center frequency $f_{k_{\mathrm{roll}}}$ of the \emph{smallest} index $k_{\mathrm{roll}}$ satisfying
\begin{equation}
    \sum_{k=0}^{k_{\mathrm{roll}}} \lvert X[k]\rvert^{2} \;\ge\; q \sum_{k=0}^{N-1} \lvert X[k]\rvert^{2},
    \qquad f_{\mathrm{roll}} \;=\; f_{k_{\mathrm{roll}}}.
\end{equation}
Higher $f_{\mathrm{roll}}$ indicates that a larger fraction of total energy lies at higher frequencies, whereas lower $f_{\mathrm{roll}}$ reflects stronger high-frequency attenuation. Spectral roll-off helps distinguish the narrow, low-frequency focus of stethoscope recordings from the broader spectral capture of smartphones, which often retain more high-frequency energy, including potential ambient noise.

\subsubsection{Statistical Analysis and Visualization}
Between-device comparisons for each feature were assessed using two-tailed Wilcoxon signed-rank tests, with statistical significance defined as $P<.05$. Kernel density estimation plots were generated to visualize distributional differences between stethoscope recordings and both the original and preprocessed smartphone signals, with identical axis scales applied to facilitate direct comparison.

\subsection{Deep Learning Approach}
Our framework builds on the AST architecture and addresses device-induced discrepancies between electronic stethoscopes and smartphones by combining a smartphone-specific preprocessing step with a directional MixStyle module. The overall training pipeline is illustrated in Fig.~\ref{fig:pipeline}.

\subsubsection{Model Architecture and Preprocessing}
Recent studies on automated lung sound analysis have reported strong performance using transformer-based encoders on time–frequency representations \cite{ref46,ref47,ref48}. We adopt the AST backbone due to its state-of-the-art performance across diverse audio classification benchmarks, demonstrating its capacity to capture complex time–frequency patterns \cite{ref49,ref46}. Each audio recording was repeat-padded to a standardized length of four seconds. Log-Mel spectrograms with 128 Mel filter banks were then computed using a 25-ms window and a 10-ms frame shift, resulting in 128-dimensional features.

We compare two data preparation streams before the shared Mel-spectrogram extraction:
\begin{itemize}
  \item \textbf{Baselines (naive combination)}: Raw stethoscope recordings at 4,000 Hz and smartphone recordings at 48,000 Hz were directly resampled to 16,000 Hz without device-specific filtering, before computing Mel features with shared parameters.
  \item \textbf{Proposed smartphone-aligned stream:} Smartphone audio was filtered using an eighth-order Butterworth low-pass filter at 1,000 Hz with zero-phase implementation and then downsampled from 48,000 Hz to 4,000 Hz. Both the stethoscope and the preprocessed smartphone signals were subsequently resampled to 16,000 Hz, and Mel features were extracted using the same shared parameters.
\end{itemize}

To enhance robustness, SpecAugment \cite{ref50} was applied to the log-Mel inputs, with up to two time masks (maximum width: 50 frames) and two frequency masks (maximum width: 20 bins) per sample. Masked regions were filled with the mean value of the corresponding spectrogram. The AST backbone employed Patch16 tokenization and positional embeddings as described in \cite{ref49}, and a linear classification head mapped the [CLS] token representation to the binary label of normal versus abnormal.

\subsubsection{Directional MixStyle for Domain Adaptation}
To mitigate sensor-specific shifts, we integrated a customized MixStyle module \cite{ref51,ref52,ref53} that operates on simple feature statistics.

\textbf{Frequency-axis statistics}:
Since device discrepancies are most pronounced along the frequency dimension, style statistics were computed as per-frequency means ($\mu$) and standard deviations ($\sigma$) on the log-Mel spectrograms.

\textbf{Source-to-target mixing}:
Because the deployment target is the smartphone, during training we adapt stethoscope features toward the smartphone style. Given a source spectrogram $x_i$ and a target spectrogram $x_j$, we first normalize $x_i$ along frequency:
\begin{equation}
  x_{i,\mathrm{norm}} = \frac{x_i - \mu_i}{\sigma_i},
\end{equation}
then compute blended statistics
\begin{equation}
  \hat{\mu} = \gamma \mu_i + (1-\gamma)\mu_j,\qquad
  \hat{\sigma} = \gamma \sigma_i + (1-\gamma)\sigma_j,
\end{equation}
where $\gamma \sim \mathrm{Beta}(\alpha,\alpha)$. The stylized feature is then given by:
\begin{equation}
  x_{\mathrm{final}} = \hat{\mu} + \hat{\sigma}\, x_{i,\mathrm{norm}}.
\end{equation}

\textbf{Where and when to mix}:
MixStyle was applied once per forward pass to the image-like log-Mel tensor immediately before the AST patch-embedding layer. Mixing was applied stochastically to the stethoscope samples only, while the smartphone samples were passed unchanged, except for standard augmentations. Multiple insertion locations were explored, and the pre-patch embedding location was selected based on validation performance.

\begin{table}[!t]
\centering
\caption{Hyperparameters for model training.}
\label{tab:hyperparams}
\begin{tabular}{@{}ll@{}}
\toprule
\textbf{Hyperparameter} & \textbf{Value} \\
\midrule
Epochs & 50 \\
Batch size & 32 \\
Optimizer & Adam \\
Learning rate & $5\times 10^{-5}$ \\
Weight decay & $1\times 10^{-6}$ \\
Scheduler & Cosine annealing \\
SpecAugment & 2 time + 2 freq masks \\
MixStyle probability $p$ & 0.5 (grid: 0.3/0.5/0.7) \\
MixStyle Beta $\alpha$ & 0.5 (grid: 0.3/0.5/0.7) \\
Insertion point & Pre-patch (before patch embedding) \\
\bottomrule
\end{tabular}
\end{table}

\textbf{Hyperparameter selection}:
The MixStyle probability $p$ and Beta shape parameter $\alpha$ were selected through a small grid search, with $p \in {0.3, 0.5, 0.7}$ and $\alpha \in {0.3, 0.5, 0.7}$, using validation folds from the primary dataset. The best configuration was $p = 0.5$ and $\alpha = 0.5$, which was used for all reported experiments. A complete summary of hyperparameters used in model training is provided in Table~\ref{tab:hyperparams}.

\begin{table*}[!ht]
\centering
\caption{Experimental setups: training sources and evaluation targets. Internal validation uses patient-stratified 5-fold splits on the primary dataset. External validation is performed on an independent smartphone-only cohort.}
\label{tab:setups}
\begin{tabular}{@{}l|cc|ccc@{}}
\toprule
\multirow{2}{*}{\textbf{Experiment Setup}} & \multicolumn{2}{c|}{\textbf{Train Data}} & \multicolumn{3}{c}{\textbf{Test Data}} \\
\cmidrule(lr){2-3} \cmidrule(lr){4-6}
& Primary Stethoscope & Primary Smartphone & Primary Stethoscope & Primary Smartphone & External Smartphone \\
\midrule
\textbf{1. Stethoscope Only}
& \checkmark &
& \checkmark &  & \checkmark \\
\textbf{2. Smartphone Only}
& & \checkmark
&  & \checkmark & \checkmark \\
\textbf{3. Naive Combine}
& \checkmark & \checkmark
&  & \checkmark & \checkmark \\
\textbf{4. Proposed Method}
& \checkmark & \checkmark
&  & \checkmark & \checkmark \\
\bottomrule
\end{tabular}

\vspace{0.25em}
\footnotesize\emph{Note:} Setup~1 is also evaluated on smartphone data (external) to quantify cross-device generalization when training solely on medical-grade recordings.
\end{table*}

\section{Results}
\label{sec:results}

\subsection{Experimental Design and Evaluation}
We evaluated four training strategies, summarized in Table~\ref{tab:setups}, using a two-stage protocol to assess both internal performance and external validation for generalizability.

\begin{itemize}
\item \textbf{Setup 1 (Stethoscope only):} The model was trained and evaluated exclusively on electronic stethoscope recordings from the primary dataset to establish a benchmark using high-quality clinical data.
\item \textbf{Setup 2 (Smartphone only):}  The model was fully fine-tuned and evaluated on 1,235 paired smartphone clips from 147 patients (758 normal and 477 abnormal) using patient-stratified 5-fold cross-validation and class-weighted cross-entropy.
\item \textbf{Setup 3 (Naive combination):} Both stethoscope and smartphone recordings were merged for training, without our smartphone-specific preprocessing or domain adaptation, to test whether simple data pooling was sufficient.
\item \textbf{Setup 4 (Proposed):} The full methodology, including smartphone-specific preprocessing and directional MixStyle, was applied during training on both modalities.
\end{itemize}

\noindent Evaluation was conducted in two stages:

\begin{itemize}
    \item \textbf{Internal Validation:} Each setup was assessed using patient-stratified 5-fold cross-validation on the primary dataset.
    All clips from the same patient, including both stethoscope recordings and paired smartphone recordings, were confined to the same cross-validation fold to prevent cross-device data leakage.
    \item \textbf{External Validation:} To evaluate generalizability, we applied the cross-validated models to an independent smartphone-only cohort collected at a different clinical site. For each fold, the checkpoint with the best validation performance was retained and subsequently tested on this external dataset.
\end{itemize}

For analysis, the crackle, wheeze, and both (crackle + wheeze) categories were collapsed into a single abnormal class, framing the task as binary classification (normal vs. abnormal). Given the inherent class imbalance in outpatient screening data, F1-score (F1), Area under the Receiver Operating Characteristic Curve (AUROC), and Area Under the Precision–Recall Curve (AUPRC) were prioritized as primary endpoints, while specificity, sensitivity, and accuracy are additionally reported for completeness.

All results are reported as means with 95\% confidence intervals (CIs). For internal validation, CIs were estimated using bootstrap resampling (1,000 iterations) on the fold-level performance scores. For external validation, CIs were computed from the five estimates obtained by applying the fold-specific models to the external cohort. Pairwise bootstrap hypothesis tests were used to assess statistical significance between setups.

\begin{figure}[!t]
    \centering
    \includegraphics[width=0.8\columnwidth]{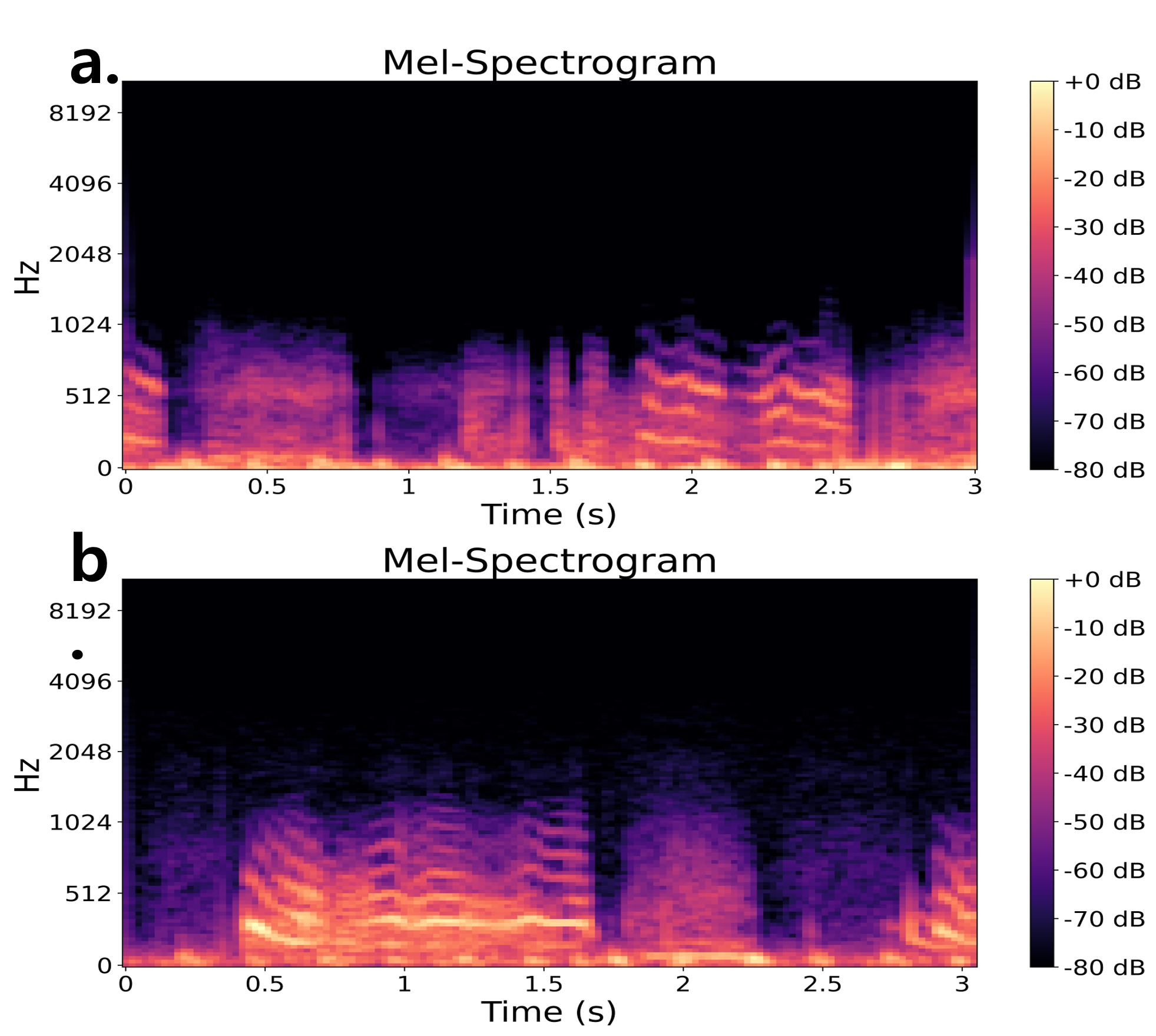}
    \caption{Log–Mel spectrograms of paired wheeze recordings from the same patient and auscultation site: (a) electronic stethoscope and (b) smartphone.}
    \label{fig:spectrograms}
\end{figure}

\subsection{Acoustic Discrepancy Between Stethoscope and Smartphone}

\subsubsection{Spectrogram Analysis}
Abnormal lung sounds such as crackles and wheezes exhibit distinctive time–frequency patterns that clearly differentiate them from normal breath sounds~\cite{ref54,ref55}. Wheezes, in particular, often appear as distinct horizontal bands in Mel spectrograms, making them visually identifiable. To compare device-specific recording characteristics, we visualized paired wheeze recordings from the same patient and auscultation site (one electronic stethoscope clip and one smartphone clip). Both spectrograms display the expected periodic banding of wheezing (Fig.~\ref{fig:spectrograms}), indicating that each device successfully captures the salient low- and mid-frequency signatures of respiratory abnormalities.

A prominent difference lies in bandwidth. The electronic stethoscope, sampled at 4,000 Hz (Nyquist 2,000 Hz), contains no energy above 2,000 Hz, appearing as blank regions at higher frequencies. In contrast, the smartphone, sampled at 48,000 Hz, preserves a much broader spectrum, including device-dependent high-frequency components and potential handling noise. Although these higher-frequency components may include clinically irrelevant artifacts, the essential wheeze structures are present in both modalities. These observations motivated our smartphone-specific preprocessing (1,000 Hz zero-phase low-pass filtering followed by downsampling to 4,000 Hz) to suppress irrelevant high-frequency energy and harmonize bandwidth prior to learning. Quantitative comparisons of these differences are presented in the next section using standard spectral descriptors.

\begin{table}[!t]
\centering
\caption{Spectral feature comparison between the stethoscope and \textbf{original} smartphone recordings (one 3~s normal segment per patient, $n{=}110$).}
\label{tab:spectral_original}
\begin{tabular}{@{}lccc@{}}
\toprule
\textbf{Feature} & \textbf{Stethoscope} & \textbf{Smartphone} & \textbf{\textit{P}-value} \\
\midrule
Spectral Centroid, mean (SD) & 77 (28) & 959 (380) & <.001 \\
Spectral Bandwidth, mean (SD) & 142 (32) & 2509 (588) & <.001 \\
Spectral Roll-off, mean (SD) & 130 (71) & 1358 (957) & <.001 \\
\bottomrule
\end{tabular}
\end{table}

\begin{table}[!t]
\centering
\caption{Spectral feature comparison between the stethoscope and \textbf{preprocessed} smartphone recordings (one 3~s normal segment per patient, $n{=}110$).}
\label{tab:spectral_preprocessed}
\begin{tabular}{@{}lccc@{}}
\toprule
\textbf{Feature} & \textbf{Stethoscope} & \textbf{Smartphone}  & \textbf{\textit{P}-value} \\
\midrule
Spectral Centroid, mean (SD) & 77 (28) & 152 (48) & <.001 \\
Spectral Bandwidth, mean (SD) & 142 (32) & 164 (33) & <.001 \\
Spectral Roll-off, mean (SD) & 130 (71) & 259 (104) & <.001 \\
\bottomrule
\end{tabular}
\end{table}

\begin{figure}[!t]
    \centering
    \includegraphics[width=0.9\columnwidth]{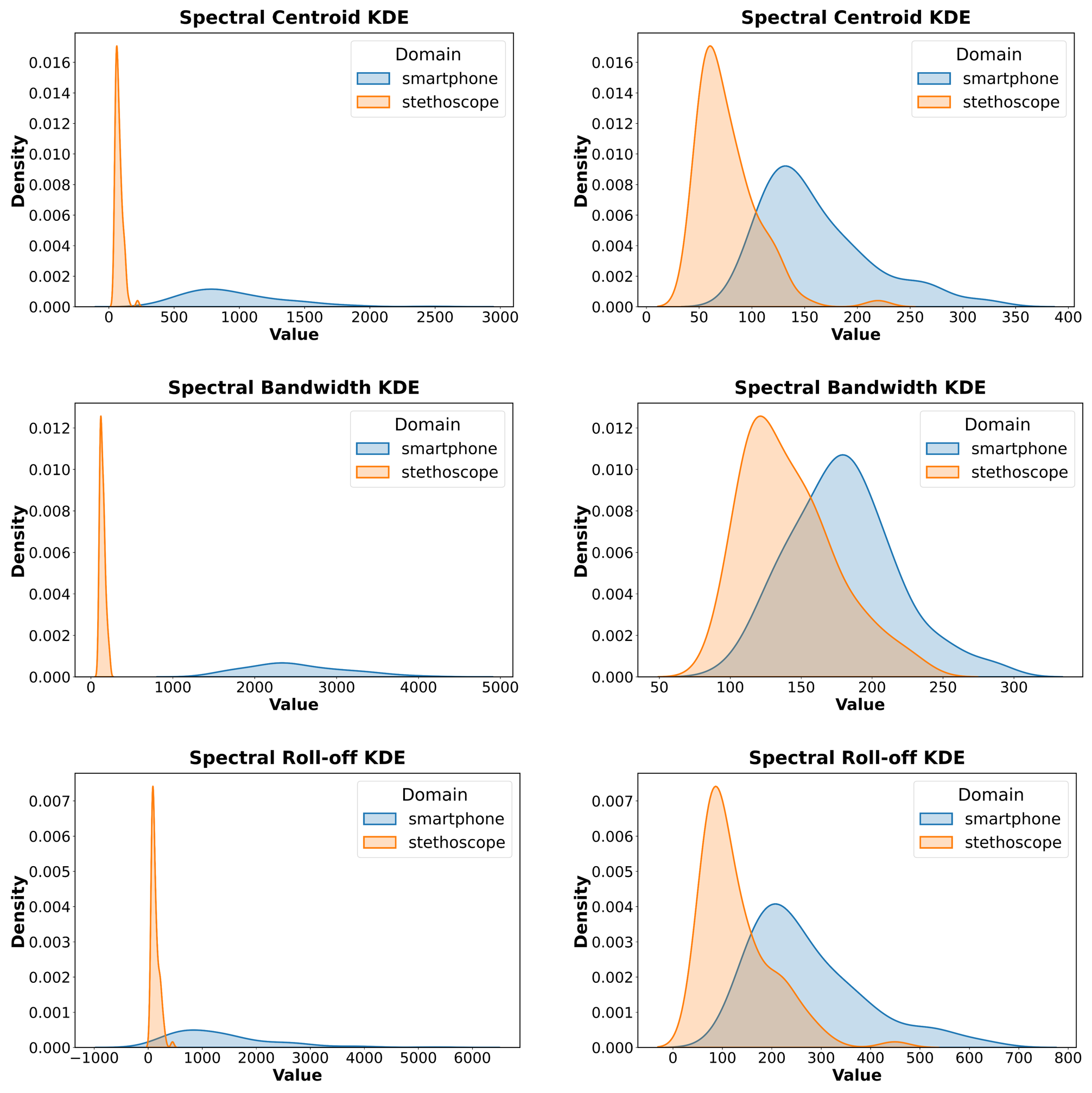}
    \caption{Kernel density estimates (KDEs) for spectral features comparing stethoscope (orange) and smartphone (blue) recordings. \\
    \textbf{Left:} Original signals. \textbf{Right:} After preprocessed signals.}
    \label{fig:kde_original}
\end{figure}

\subsubsection{Spectral Feature Analysis}
We quantified device differences on 110 paired normal recordings by computing three standard spectral descriptors: spectral centroid, spectral bandwidth, and spectral roll-off (85\%) \cite{ref43,ref44}. To avoid over-representing any subject, exactly one 3~s segment per patient was included.

On the original unprocessed signals (Table~\ref{tab:spectral_original}), the stethoscope exhibited a markedly lower spectral centroid (mean $77\pm28$~Hz) compared with the smartphone ($959\pm380$~Hz), indicating a pronounced shift toward higher frequencies in the latter (two-sided Wilcoxon signed-rank test, $z{=}11.19$, $P{<}.001$). Similar differences were observed for spectral bandwidth ($142\pm32$~Hz vs.\ $2{,}509\pm588$~Hz; $z{=}11.19$, $P{<}.001$) and spectral roll-off ($130 \pm 71$~Hz vs.\ $1{,}358 \pm 957$~Hz; $z{=}11.10$, $P{<}.001$). The clear distributional separation between devices on the original signals is illustrated by the left panel of Fig.~\ref{fig:kde_original}.

To mitigate these discrepancies, we applied a smartphone-specific preprocessing pipeline consisting of zero-phase eighth-order Butterworth low-pass filtering at 1,000 Hz, followed by downsampling to 4,000~Hz to match the stethoscope. After preprocessing (Table~\ref{tab:spectral_preprocessed}), the smartphone centroid, bandwidth, and roll-off converged substantially toward the stethoscope profile (centroid $152 \pm 48$~Hz; bandwidth $164 \pm 33$~Hz; roll-off $259 \pm 104$~Hz; all $P{<}.001$ vs.\ stethoscope). The kernel density estimates in the right panel of Fig.~\ref{fig:kde_original} further confirm this alignment. Although small residual differences remained, the distributions were far more comparable, providing a harmonized input space for downstream learning.

\begin{table*}[!t]
\centering
\caption{Primary-dataset performance across experimental setups (patient-stratified five-fold cross-validation). Values are means with 95\% CIs in parentheses. Bold indicates the best performance within the smartphone target domain (Setups~2--4). Setup~1 (shaded) reflects a stethoscope-domain upper bound and is not a primary comparator for smartphone deployment.}
\label{tab:performance_primary}
\resizebox{\textwidth}{!}{%
    \begin{tabular}{@{}l|ccc|ccc@{}}
    \toprule
    \multirow{2}{*}{\textbf{Setup}} & \multicolumn{6}{c}{\textbf{Primary Dataset}} \\
    \cmidrule(lr){2-4} \cmidrule(lr){5-7}
     & Specificity & Sensitivity & Accuracy & F1 & AUROC & AUPRC \\
    \midrule
    \rowcolor{gray!12}
    1.\ Stethoscope Only
    & 87.50 \,(84.82--90.19)
    & 86.12 \,(81.36--90.88)
    & 86.07 \,(85.31--86.63)
    & 0.850 \,(0.835--0.866)
    & 0.930 \,(0.922--0.937)
    & 0.927 \,(0.916--0.938)  \\
    2.\ Smartphone Only
    & 88.01 \,(85.57--90.46)
    & 72.71 \,(62.18--81.36)
    & 82.42 \,(78.02--86.55)
    & 0.732 \,(0.669--0.795)
    & 0.862 \,(0.829--0.893)
    & 0.806 \,(0.754--0.857)  \\
    3.\ Naive Combine
    & 81.55 \,(65.04--91.65)
    & 71.87 \,(59.07--84.67)
    & 78.81 \,(72.82--84.82)
    & 0.708 \,(0.658--0.775)
    & 0.834 \,(0.787--0.880)
    & 0.796 \,(0.754--0.845) \\
    \textbf{4.\ Proposed Method}
    & \textbf{91.07} \,\textbf{(86.58--95.56)}
    & \textbf{78.02} \,\textbf{(75.66--80.68)}
    & \textbf{86.35} \,\textbf{(83.67--89.03)}
    & \textbf{0.802} \,\textbf{(0.756--0.848)}
    & \textbf{0.911} \,\textbf{(0.881--0.932)}
    & \textbf{0.890} \,\textbf{(0.854--0.923)}  \\
    \bottomrule
    \end{tabular}%
}
\end{table*}

\begin{table*}[!t]
\centering
\caption{External-dataset performance across experimental setups. Values are means with 95\% CIs in parentheses. Bold indicates the best performance within the smartphone target domain (Setups~2--4).}
\label{tab:performance_external}
\resizebox{\textwidth}{!}{%
    \begin{tabular}{@{}l|ccc|ccc@{}}
    \toprule
    \multirow{2}{*}{\textbf{Setup}} & \multicolumn{6}{c}{\textbf{External Dataset}} \\
    \cmidrule(lr){2-4} \cmidrule(lr){5-7}
     & Specificity & Sensitivity & Accuracy & F1 & AUROC & AUPRC \\
    \midrule
    1.\ Stethoscope Only
    & 96.20 \,(95.04--97.11)
    & 01.85 \,(00.98--02.71)
    & 55.44 \,(54.88--55.96)
    & 0.034 \,(0.018--0.050)
    & 0.388 \,(0.341--0.434)
    & 0.366 \,(0.342--0.391) \\
    2.\ Smartphone Only
    & 73.86 \,(58.25--85.66)
    & 69.73 \,(61.09--79.34)
    & 72.12 \,(67.45--75.90)
    & 0.679 \,(0.657--0.705)
    & 0.767 \,(0.737--0.793)
    & 0.760 \,(0.733--0.785) \\
    3.\ Naive Combine
    & 70.36 \,(40.80--87.81)
    & 64.37 \,(51.91--79.56)
    & 67.83 \,(56.49--75.02)
    & 0.630 \,(0.587--0.674)
    & 0.779 \,(0.738--0.820)
    & 0.735 \,(0.699--0.769) \\
    \textbf{4.\ Proposed Method}
    & \textbf{84.06} \,\textbf{(81.75--86.46)}
    & \textbf{72.46} \,\textbf{(66.01--78.91)}
    & \textbf{79.17} \,\textbf{(77.74--80.60)}
    & \textbf{0.744} \,\textbf{(0.713--0.773)}
    & \textbf{0.862} \,\textbf{(0.834--0.879)}
    & \textbf{0.822} \,\textbf{(0.799--0.840)} \\
    \bottomrule
    \end{tabular}%
}
\end{table*}

\begin{figure*}[!t]
    \centering
    \includegraphics[width=0.9\textwidth, height=4.8cm]{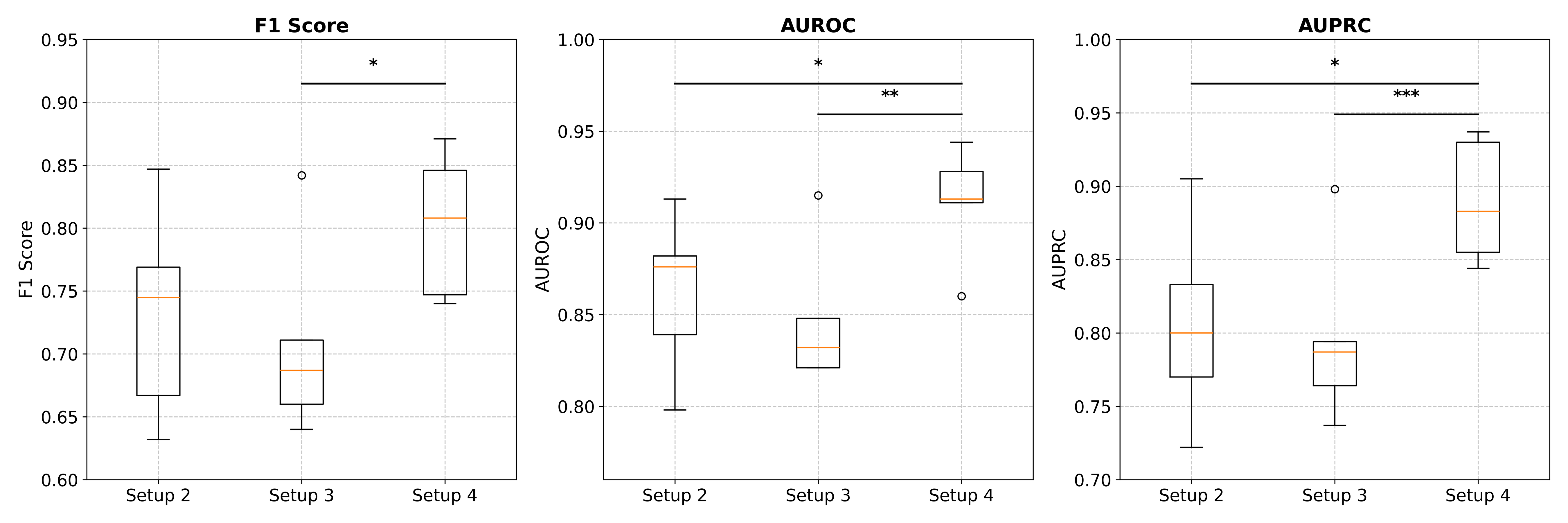}
    \caption{Box plots of \textbf{F1-score}, \textbf{AUROC} and \textbf{AUPRC} for Setups~2--4 on the \textbf{primary} smartphone tests. Horizontal bars with asterisks denote bootstrap-based pairwise significance (*: $P{<}.05$, **: $P{<}.01$, ***:$P{<}.001$).}
    \label{fig:boxplots_primary}
\end{figure*}

\begin{figure*}[!t]
    \centering
    \includegraphics[width=0.9\textwidth,height=4.8cm]{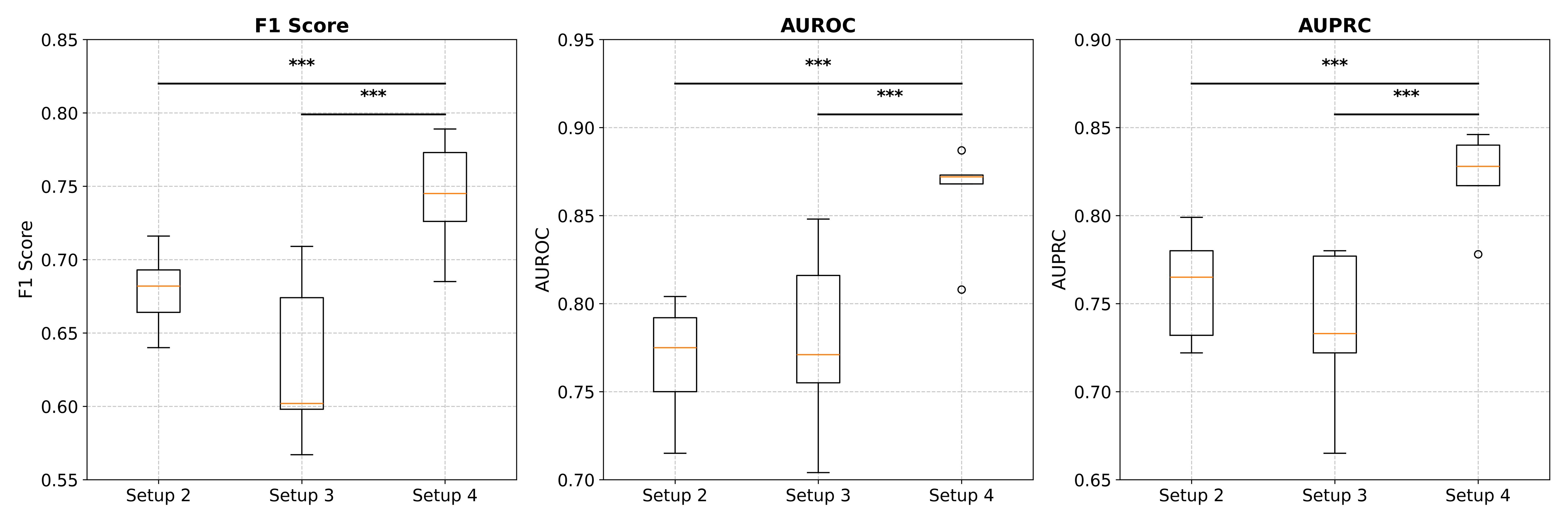}
    \caption{Box plots of \textbf{F1-score}, \textbf{AUROC} and \textbf{AUPRC} for Setups~2--4 on the \textbf{external} smartphone tests. Horizontal bars with asterisks denote bootstrap-based pairwise significance (*: $P{<}.05$, **: $P{<}.01$, ***:$P{<}.001$).}
    \label{fig:boxplots_external}
\end{figure*}

\subsection{Deep Learning Performance}

\subsubsection{Primary and External Validation Performance}
All deep learning experiments were conducted using an NVIDIA RTX A6000 GPU. For a 4-s input segment, AST contained 87.19 million parameters and required 40.05 GMACs, whereas CNN10 contained 4.69 million parameters and required 5.18 GMACs. The results of the four training strategies defined in the Methods section are summarized in Table~\ref{tab:performance_primary} for the primary dataset and Table~\ref{tab:performance_external} for the external cohort.

On the primary dataset, the performance trends confirmed our hypotheses. The \textit{Stethoscope Only} model (Setup~1) established a strong in-domain reference (F1$=0.850$, AUROC$=0.930$, AUPRC$=0.927$), reflecting the benefit of high-quality clinical-grade recordings. In contrast, the \textit{Smartphone Only} model (Setup~2) underperformed (F1$=0.732$), and the \textit{Naive Combination} strategy (Setup~3), which simply merged stethoscope and smartphone recordings for joint training, further degraded performance (F1$=0.708$), demonstrating that unaligned pooling exacerbates device-induced conflicts. By comparison, our \textit{Proposed Method} (Setup~4), which integrates smartphone-specific preprocessing with directional MixStyle, achieved the best results in the smartphone domain (F1$=0.802$, AUROC$=0.911$, AUPRC$=0.890$), as shown in Table~\ref{tab:performance_primary}.

\begin{figure*}[!t]
    \centering
    \includegraphics[width=\textwidth]{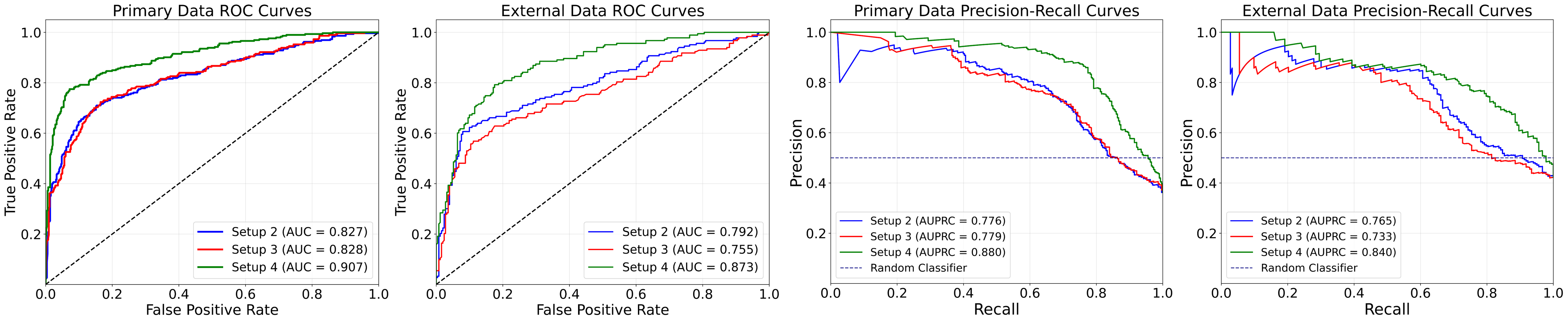}
    \caption{Receiver Operating Characteristic (ROC) and Precision-Recall (PR) curves for Setup~2 (blue), Setup~3 (red), and the \textbf{Proposed} Setup~4 (green) on both the \textbf{primary and external validation datasets}.}
    \label{fig:roc_prc}
\end{figure*}

\begin{table*}[!t]
\centering
\caption{Ablation of smartphone-specific preprocessing and directional MixStyle. Metrics are mean (95\% CI).}
\label{tab:ablation}
\resizebox{\textwidth}{!}{%
    \begin{tabular}{@{}l|ccc|ccc@{}}
    \toprule
    \multirow{2}{*}{\textbf{Method}} & \multicolumn{3}{c|}{\textbf{Primary Dataset}} & \multicolumn{3}{c}{\textbf{External Validation Dataset}} \\
    \cmidrule(lr){2-4} \cmidrule(lr){5-7}
    & \textbf{F1} & \textbf{AUROC} & \textbf{AUPRC} & \textbf{F1} & \textbf{AUROC} & \textbf{AUPRC} \\
    \midrule
    No SSP, No MixStyle
    & 0.708 \,(0.658--0.775)
    & 0.834 \,(0.787--0.880)
    & 0.796 \,(0.754--0.845)
    & 0.630 \,(0.587--0.674)
    & 0.779 \,(0.738--0.820)
    & 0.735 \,(0.699--0.769) \\
    SSP Only
    & 0.783 (0.739--0.821) & 0.881 (0.850--0.912) & 0.852 (0.798--0.906)
    & 0.703 (0.662--0.748) & 0.822 (0.778--0.860) & 0.779 (0.747--0.803) \\
    MixStyle Only
    & 0.691 (0.614--0.792) & 0.815 (0.762--0.868) & 0.772 (0.719--0.849)
    & 0.672 (0.628--0.714) & 0.803 (0.781--0.828) & 0.750 (0.735--0.773) \\
    \textbf{SSP + MixStyle}
    & \textbf{0.802} \,\textbf{(0.756--0.848)}
    & \textbf{0.911} \,\textbf{(0.881--0.932)}
    & \textbf{0.890} \,\textbf{(0.854--0.923)}
    & \textbf{0.744} \,\textbf{(0.713--0.773)}
    & \textbf{0.862} \,\textbf{(0.834--0.879)}
    & \textbf{0.822} \,\textbf{(0.799--0.840)} \\
    \bottomrule
    \end{tabular}%
}
\end{table*}

On the external validation dataset, the same ranking of methods was reproduced, underscoring the robustness of our framework (Table~\ref{tab:performance_external}). The \textit{Stethoscope Only} model failed to generalize (F1$=0.034$), highlighting the severity of the domain gap. Both the \textit{Smartphone Only} and \textit{Naive Combination} baselines also generalized poorly (F1$=0.679$ and F1$=0.630$, respectively), indicating continued sensitivity to site and population shifts. In stark contrast, our \textit{Proposed Method} maintained strong performance, achieving F1$=0.744$, AUROC$=0.862$, and AUPRC$=0.822$. This result, obtained on an independent smartphone-only cohort from a different hospital, substantially outperformed all alternatives and provides compelling evidence of the framework’s translational potential for real-world deployment.

\subsubsection{Detailed Visual and Statistical Analysis}
The quantitative gains were supported by detailed visual and statistical analyses. Performance distributions for each setup on the primary and external datasets are visualized as box plots in Figs.~\ref{fig:boxplots_primary} and~\ref{fig:boxplots_external}, respectively. Each box represents the distribution of performance across the five cross-validation folds or model checkpoints. In both evaluation settings, our \textit{Proposed Method} (Setup~4) achieved higher median values and exhibited a consistently higher distribution for F1, AUROC, and AUPRC compared with the baselines. As indicated by horizontal bars, these improvements over both the \textit{Smartphone Only} (Setup~2) and \textit{Naive Combine} (Setup~3) baselines were statistically significant.

Fig.~\ref{fig:roc_prc} provides a threshold-independent view of performance by showing ROC and PR curves. Across both the primary and external datasets, the curve for our proposed method (Setup~4, green) consistently outperformed those of the baseline models (Setups~2 and~3). The superior position of the PR curve for Setup~4 is particularly noteworthy, as PR is generally more informative than ROC in imbalanced datasets, confirming a more favorable precision-recall trade-off.

On the primary dataset, our proposed method (Setup~4) improved the true positive rate for abnormal cases to 78\% compared with 67\% for the Smartphone Only baseline (Setup~2), while simultaneously reducing the false positive rate from 12\% to 9\%. This in-domain improvement was also preserved on the external cohort, where Setup~4 achieved a true positive rate of 72\% versus 68\% and reduced the false positive rate from 23\% to 16\%. These balanced gains in both sensitivity and specificity, validated on an independent clinical site, highlight the practical potential of the proposed framework for screening applications, where minimizing missed cases is as critical as avoiding excessive false alarms.

\subsubsection{Ablation of Proposed Components}

To disentangle the individual and combined contributions of our two main components—smartphone-specific preprocessing (SSP) and directional MixStyle—we conducted a detailed ablation study. The results, summarized in Table~\ref{tab:ablation},  quantify the individual and combined effects of SSP and MixStyle on both the primary and external datasets.

The baseline model without either component (\emph{i.e.}, the Naive Combine setup) established weak performance on both the primary (F1${=}0.708$) and external (F1${=}0.630$) datasets. Adding SSP alone  marginally improved performance, particularly on the primary dataset (F1 rises to 0.783, $\Delta{+}0.075$, $P{=}.046$), with concordant trends in AUROC (0.834$\rightarrow$0.881) and AUPRC (0.796$\rightarrow$0.852), confirming that spectral alignment is a critical foundation for effective learning.

In contrast, applying directional MixStyle alone produced mixed results. While it improved external generalization (F1 from 0.630 to 0.672), it slightly reduced performance on the primary dataset (F1 from 0.708 to 0.691). This suggests that style mixing without prior spectral alignment can introduce feature conflicts during training, even as it encourages representations that are less dependent on source-domain characteristics.

When SSP and directional MixStyle were combined in the proposed method, the two components showed complementary behavior, but the incremental benefit of MixStyle was modest and not consistently significant across all metrics. SSP was the primary driver of in-domain gains (F1 0.708$\rightarrow$0.783), while directional MixStyle contributed a modest, target-domain-oriented refinement that was most visible in external precision–recall behavior (AUPRC 0.779$\rightarrow$0.822). The combined approach achieved the highest smartphone-domain performance (primary F1$=0.802$; external F1$=0.744$), though the additional F1 gain from MixStyle over SSP alone was not always statistically significant.

\begin{figure}[!t]
    \centering
    \includegraphics[width=0.99\columnwidth]{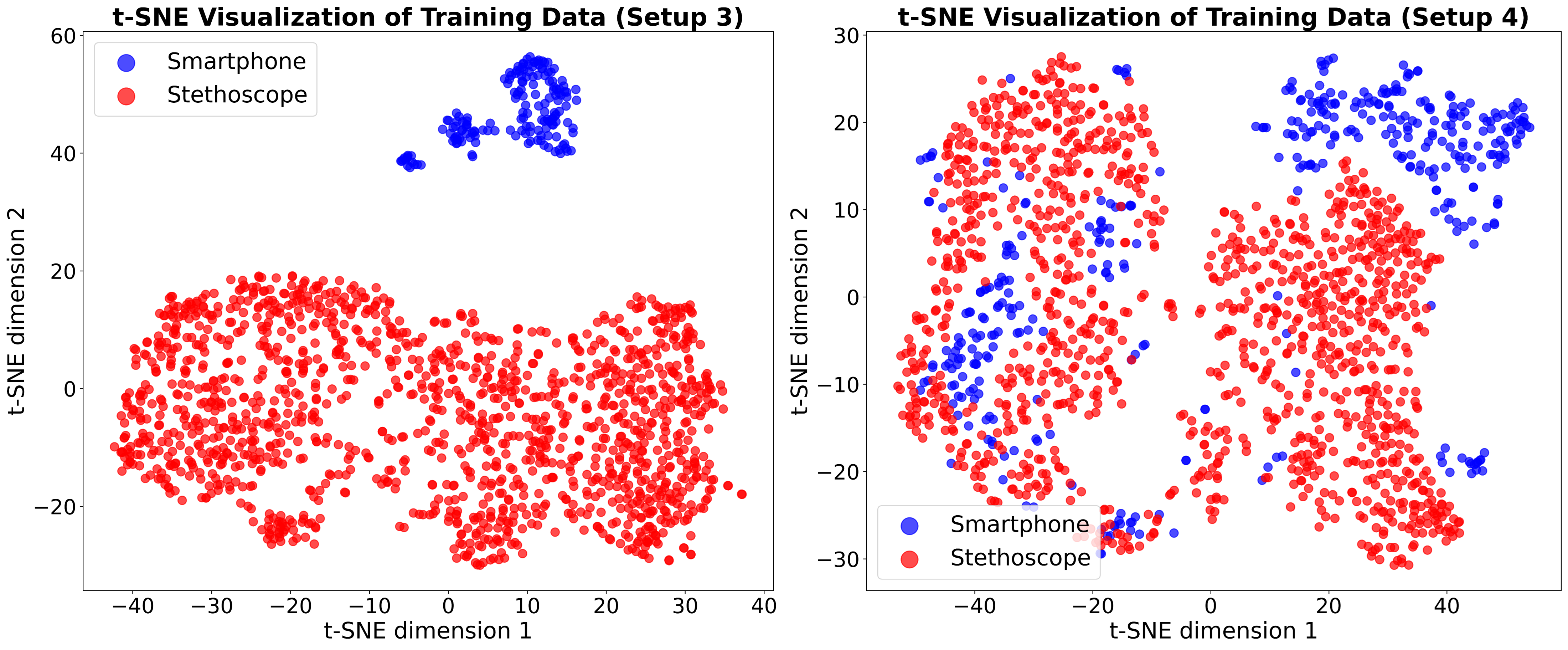}
    \caption{t-SNE of learned features. \textbf{Naive Combination} (Setup~3) shows device-separated clusters (red: stethoscope, blue: smartphone). \textbf{Proposed} (Setup~4) exhibits improved overlap and reduced device separation.}
    \label{fig:tsne}
\end{figure}

\subsubsection{Feature-Space Analysis (t-SNE)}
Fig.~\ref{fig:tsne} provides a qualitative view of the feature space. Without adaptation (Setup~3), the features learned from stethoscope and smartphone data form distinct, device-specific clusters. With our proposed method (Setup~4), the separation between devices is substantially reduced, and the clusters overlap to a much greater degree. This visual evidence supports the conclusion that our method learns more device-invariant features, consistent with the quantitative gains reported in Tables~\ref{tab:performance_primary} and~\ref{tab:performance_external}.

\subsection{Analyses for Clinical and Deployment Context}
\label{sec:additional_analyses}

Beyond discrimination performance on clean test data, we conducted four deployment-oriented analyses: (i) robustness to realistic background noise, (ii) comparison with capacity-controlled CNN baselines and a linear-probe AST, (iii) benchmarking against alternative domain-adaptation methods, and (iv) probability calibration for human-in-the-loop use.

\begin{table}[t]
\caption{Noise-stress test on the external smartphone cohort. All values are F1-scores averaged over 5 fold models trained on the primary dataset.}
\label{tab:noise_stress}
\centering
\scriptsize
\begin{tabular}{lccc}
\toprule
Model / Training setup
  & Clean
  & 30 dB SNR
  & 20 dB SNR \\
\midrule
Naive Combination         & 0.630 & 0.339 & 0.236 \\
CNN10 (fine-tuned)        & 0.738 & 0.623 & 0.453 \\
SSP + MixStyle (proposed) & \textbf{0.744} & \textbf{0.653} & \textbf{0.583} \\
\bottomrule
\end{tabular}
\end{table}

\begin{table*}[t]
\caption{(A) Capacity-controlled comparison between light CNNs and the AST backbone within the SSP+MixStyle framework. \\
(B) Benchmark of directional MixStyle against alternative domain-adaptation methods on the AST+SSP backbone. \\
All metrics are 5-fold cross-validation means on the primary dataset and 5-fold model averages on the external cohort.}
\label{tab:extra_models}
\centering
\scriptsize
\begin{minipage}{0.495\textwidth}
\centering
\textbf{(A) Capacity-controlled comparison}\\[0.3em]
{%
\setlength{\tabcolsep}{3pt}
\begin{tabular}{lcccccc}
\toprule
\multirow{2}{*}{Model}
  & \multicolumn{3}{c}{Primary}
  & \multicolumn{3}{c}{External} \\
\cmidrule(lr){2-4} \cmidrule(lr){5-7}
  & F1 & AUROC & AUPRC
  & F1 & AUROC & AUPRC \\
\midrule
CNN10 (scratch)        & 0.769 & 0.900 & 0.860 & 0.722 & 0.844 & 0.812 \\
CNN10 (fine-tuned)     & 0.777 & 0.895 & 0.852 & 0.738 & 0.854 & 0.818 \\
AST (linear probe)     & 0.627 & 0.770 & 0.684 & 0.709 & 0.826 & 0.765 \\
AST (fine-tuned)       & \textbf{0.802} & \textbf{0.911} & \textbf{0.890} & \textbf{0.744} & \textbf{0.862} & \textbf{0.822} \\
\bottomrule
\end{tabular}
}%
\end{minipage}
\hfill
\begin{minipage}{0.495\textwidth}
\centering
\textbf{(B) Domain-adaptation methods on AST+SSP}\\[0.3em]
{%
\setlength{\tabcolsep}{3pt}
\begin{tabular}{lcccccc}
\toprule
\multirow{2}{*}{Method}
  & \multicolumn{3}{c}{Primary}
  & \multicolumn{3}{c}{External} \\
\cmidrule(lr){2-4} \cmidrule(lr){5-7}
  & F1 & AUROC & AUPRC
  & F1 & AUROC & AUPRC \\
\midrule
AST + SSP       & 0.783 & 0.881 & 0.852 & 0.703 & 0.822 & 0.779 \\
+ DANN                  & 0.785 & 0.891 & 0.841 & 0.688 & \textbf{0.862} & 0.813 \\
+ Deep CORAL            & 0.795 & 0.897 & 0.855 & 0.735 & 0.848 & 0.805 \\
+ MixStyle (Proposed) & \textbf{0.802} & \textbf{0.911} & \textbf{0.890} & \textbf{0.744} & \textbf{0.862} & \textbf{0.822} \\
\bottomrule
\end{tabular}
}%
\end{minipage}
\end{table*}

\begin{figure}[t]
    \centering
    \includegraphics[width=0.9\columnwidth]{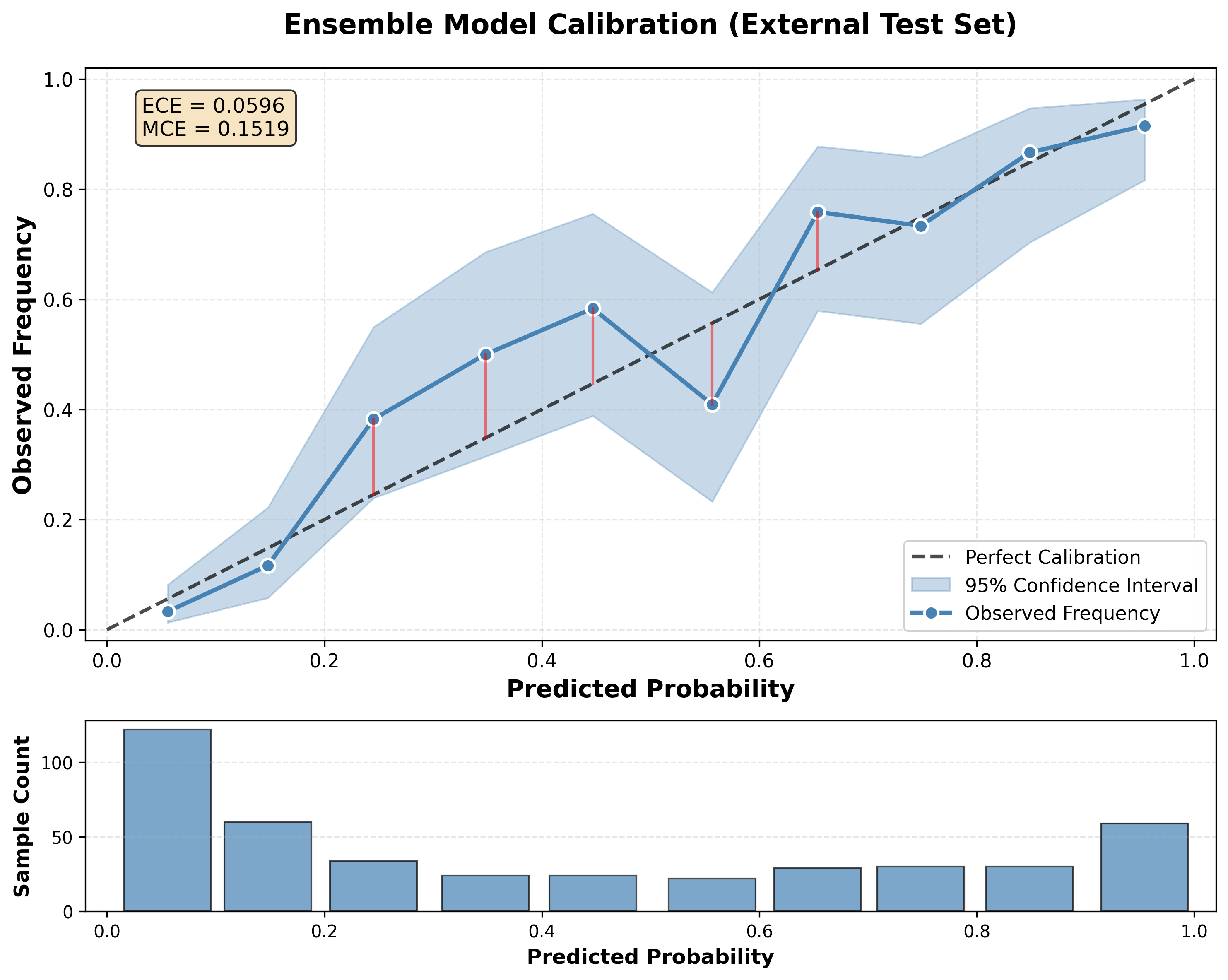}
    \caption{Reliability diagram of the proposed SSP+MixStyle model
    on the external smartphone cohort (5-fold ensemble).}
    \label{fig:calibration}
\end{figure}

\subsubsection{Noise-Stress Test}

As a proxy for at-home use, we added

child speech, whisper, and clothing-rub noise
 clips drawn
 from AudioSet\cite{gemmeke2017audio} to the external smartphone recordings at SNRs of 30 and 20~dB (Table~\ref{tab:noise_stress}).
 Each noise clip was scaled to the target SNR relative to the RMS energy of the clean lung-sound clip and added in the time domain before feature extraction. The stress test was applied only to the external smartphone recordings, while stethoscope recordings were left unmodified.
 As expected, F1s decreased for all models as noise increased; however, the proposed SSP+MixStyle model exhibited the smallest performance degradation across noise levels. At 20~dB, the Naive-Combination model dropped sharply from 0.630 (clean) to 0.236, whereas SSP+MixStyle retained an F1 of 0.583 and outperformed the fine-tuned CNN10 baseline (0.453), supporting its robustness under realistic home-noise conditions.

\subsubsection{Capacity-Controlled CNN and Linear-Probe Baselines}

Table~\ref{tab:extra_models}(A) compares lighter CNNs with the AST backbone under the combined stethoscope–smartphone training setting of Setup 4, which incorporates SSP and directional MixStyle. In this comparison, CNN10 was trained either from scratch or by full fine-tuning from pretrained weights, while AST was evaluated using either a frozen-encoder linear probe or full fine-tuning of the pretrained backbone and classifier. On the primary dataset, the fully fine-tuned AST achieved the best performance (F1 0.802, AUROC 0.911, AUPRC 0.890), clearly outperforming both CNN10 variants (F1 $\leq$ 0.777) and the AST linear probe (F1 0.627) within the combined-modality SSP+MixStyle setting. In the external cohort, the performance gap between the fine-tuned AST and CNN10 narrowed (F1: 0.744 vs. 0.738; AUROC: 0.862 vs. 0.854; AUPRC: 0.822 vs. 0.818), likely due to the increased difficulty of cross-site generalization. Overall, these findings support the use of AST as the backbone of our combined-modality framework. However, this comparison was limited to the combined training setting, and the relative performance of AST and compact CNNs under smartphone-only training remains to be evaluated.

\subsubsection{Comparison with Alternative Domain-Adaptation Methods}

To contextualize directional MixStyle among domain adaptation strategies, we benchmarked it against AST+SSP without explicit DA, Deep CORAL~\cite{ref59}, and DANN~\cite{ref58}, all under matched training budgets (Table XI(B)). On the primary dataset, MixStyle yielded the highest F1 (0.802), slightly outperforming Deep CORAL (0.795) and more clearly DANN (0.785). On the external smartphone cohort, MixStyle again provided the strongest generalization (F1 0.744 vs. 0.735 for CORAL and 0.688 for DANN), indicating that lightweight feature-statistic alignment is better suited to this acoustic device shift, characterized by limited target-domain data and implicit domain labels, than adversarial domain confusion.

\subsubsection{Probability Calibration for Human-in-the-Loop Screening}

Because our system is intended for decision support rather than autonomous diagnosis, we evaluated probability calibration on the external smartphone cohort using a 5-fold ensemble of SSP+MixStyle models (Fig.~\ref{fig:calibration}). The ensemble achieved an expected calibration error (ECE) of approximately 0.06 and a Brier score of 0.13, with reliability curves closely following the ideal diagonal. These results indicate that the model’s confidence estimates are well-calibrated and stable despite class imbalance. Such reliable estimates can support probability-threshold policies tailored to the intended workflow, such as prioritizing sensitivity for triage or adopting a more balanced operating point for routine screening.

\section{Discussion}
\label{sec:discussion}

\subsection{Principal Findings}
Our work presents a practical and validated framework for developing AI-driven screening models for remote pediatric respiratory monitoring. We demonstrated that a transformer-based classifier, when trained with a smartphone-specific preprocessing pipeline and a directional MixStyle strategy, can deliver reliable pediatric lung sound classification on smartphones within a human-in-the-loop decision-support setting. Importantly, the model preserved strong generalization when tested on an independent external cohort, which supports its potential for real-world deployment as an assistive tool rather than indicating full readiness for autonomous clinical use.

Our experiments clearly delineate the challenges of direct cross-device integration and the limitations of naive data pooling strategies.  The Stethoscope Only model (Setup~1) established a strong in-domain reference on electronic stethoscope data and reaffirmed the value of high-quality medical-grade recordings. At the same time, its failure to generalize to smartphone recordings (Tables~\ref{tab:performance_primary} and \ref{tab:performance_external}) quantitatively highlighted the severity of the cross-device domain gap. Simply pooling heterogeneous recordings without alignment (Naive Combination, Setup~3) also underperformed the Smartphone Only model (Setup~2), which confirmed that unaligned merging of stethoscope and smartphone data can amplify device-specific conflicts. By comparison, the proposed SSP plus MixStyle configuration (Setup~4) achieved the best performance in the smartphone deployment domain across both internal and external evaluations, as reflected by F1, AUROC, and AUPRC in Tables~\ref{tab:performance_primary} and \ref{tab:performance_external} and by the ROC and PR curves in Fig.~\ref{fig:roc_prc}. Ablation results further showed that smartphone-specific preprocessing is the primary driver of performance gains, while directional MixStyle provides a more modest and complementary contribution, especially for external generalization.

\subsection{Interpretation and Mechanism}
The effectiveness of our framework arises from two complementary strategies.

First, the device-guided signal preprocessing, involving low-pass filtering and downsampling, served as a crucial step for domain harmonization. By aligning the spectral envelope of smartphone signals with that of stethoscope recordings before feature extraction, we created a more uniform input space that reduced the burden on the model to disentangle device-specific artifacts from clinically relevant acoustic cues.

Second, the directional MixStyle module acted as a complementary, feature-level regularizer whose impact was most evident in the external-domain precision--recall trade-off. By injecting smartphone-style statistics into stethoscope features immediately before patch embedding, the MixStyle module guided the model to better address frequency-axis discrepancies, where device-induced mismatches are most pronounced. The source-to-target directionality encourages the model to leverage abundant, high-quality stethoscope data while reducing sensitivity to stylistic variations in the smartphone domain.

Consistent with the ablation results, smartphone-specific preprocessing accounts for most of the in-domain performance gain, whereas directional MixStyle provides a beneficial contribution to external generalization. The t-SNE analysis (Fig.~\ref{fig:tsne}) is consistent with this interpretation: under naive pooling (Setup 3), features from stethoscope and smartphone recordings form clearly separated clusters, reflecting the unresolved device gap. In contrast, with our proposed method (Setup~4), directional mixing is associated with reduced inter-device separation and increased cluster overlap. This visual evidence suggests that the proposed strategy promotes more device-invariant feature learning than unaligned data pooling, in line with the quantitative findings.

\subsection{Clinical Implications}

A screening workflow built on ubiquitous smartphones could substantially expand access to pediatric respiratory assessment. On the external validation cohort, our model achieved an F1 of 0.744, an AUROC of 0.862, and an AUPRC of 0.822, and it maintained reasonable performance under simulated home noise (F1$=0.583$ at 20~dB SNR; Table~\ref{tab:noise_stress}), supporting its potential as a promising decision-support tool in outpatient or home settings. In this workflow, caregivers capture short recordings at standard auscultation sites, and the AI system flags abnormal patterns for clinician review, thereby facilitating early triage and timely referrals.

Because the primary smartphone dataset was class-imbalanced (reflecting an outpatient, non-emergency population), traditional accuracy metrics provide a limited perspective. By focusing on F1, AUROC, and AUPRC, we adopted more conservative and clinically meaningful endpoints. Even under this evaluation, the strong external results suggest that smartphone-first screening could be a feasible component of remote patient monitoring, particularly when combined with clinician oversight. This could be particularly impactful for conditions such as asthma or early-stage pneumonia, where timely identification can prevent progression to severe illness.

In practice, such a system should operate in a human-in-the-loop mode as a decision-support tool rather than a stand-alone diagnostic. The calibrated probability estimates observed in our reliability analysis (ECE $\approx 0.06$, Brier score $0.13$; Fig.~\ref{fig:calibration}) support the interpretability of model confidence and may facilitate clinically meaningful follow-up prioritization.
The sensitivity--specificity balance can be adjusted through the decision threshold, which should be calibrated to the intended use case, such as triage versus longitudinal monitoring.

\subsection{Limitations and Future Work}
Despite the promising results, this study has several limitations.  First, the external validation cohort was modest in size ($N=48$), which limits statistical power for assessing population-level generalization. Nonetheless, it provided a critical proof-of-concept showing that the proposed domain adaptation framework can withstand combined site and population shifts. Second, all data were collected in controlled clinical environments,  and home-use conditions were approximated only through a synthetic noise-stress test on the external cohort. Although the proposed model demonstrated relatively robust performance under added child speech and clothing-rub noise compared to baseline methods, real-world caregiver-operated home use remains to be established. Third, recordings were limited to a single smartphone model (iPhone 13), which allowed us to isolate site and population effects but did not address cross-device robustness across heterogeneous smartphone hardware and microphone configurations.  Site-level performance was not reported because clinical labels were assigned at the session level rather than per auscultation site, such as RUL, LUL, LLL, or RLL. Finally, our DA comparison was limited to Deep CORAL and DANN as representative non-adversarial and adversarial baselines under a shared backbone and training budget. Decision-boundary methods such as MCD~\cite{ref-mcd} and CDAN~\cite{ref-cdan}, and test-time adaptation methods such as TENT~\cite{ref-tent} and SHOT~\cite{ref-shot}, were not evaluated.

Future work will address these limitations. We plan prospective at-home data collection with caregiver-operated smartphones, coupled with denoising, artifact detection, and quality-control mechanisms, with expansion to larger, multi-site cohorts. We will extend evaluation across multiple smartphone models and vendors, exploring device-conditional normalization, short calibration recordings, and test-time adaptation strategies.

\subsection{Conclusion}
This study demonstrates that combining signal-level spectral alignment as the primary driver with a directional MixStyle strategy as a complementary regularizer at the feature level can substantially mitigate device discrepancies between clinical-grade stethoscopes and consumer-grade smartphones. Through both internal cross-validation and independent external validation, our framework achieved encouraging generalization, underscoring its potential for deployment in outpatient and smartphone-based screening environments. These findings provide a proof-of-concept for scalable and cost-effective pediatric respiratory screening within RPM workflows, positioning the proposed system as a calibrated, human-in-the-loop decision-support tool that can prioritize children for expert review rather than replace clinical judgment. In this role, smartphone-based lung sound analysis can support earlier, data-driven pediatric care while maintaining clinician oversight. Future extensions to at-home data collection and multi-device evaluation will further strengthen the translational readiness of this approach.

\section{Data and Code Availability}
The source code for preprocessing, model training, and inference is publicly available at \url{https://github.com/wa976/smartphone-lung-sound-DA.git}. Clinical datasets are not publicly available due to patient privacy and IRB restrictions, but de-identified data may be made available upon reasonable request to the corresponding author under a data-sharing agreement.

\section*{REFERENCES}

\bibliographystyle{IEEEtran}
\bibliography{mybib}

\end{document}